\documentclass[aps,prb,twocolumn,superscriptaddress,amsmath,amssymb]{revtex4-1}
\usepackage{graphicx}
\usepackage{dcolumn}
\usepackage{bm}
\usepackage{xcolor}
\usepackage[colorlinks=true,citecolor=blue,linkcolor=black,urlcolor=blue]{hyperref}
\setcitestyle{numbers,square,citesep={,}}

\begin{document}
\title{Nonvolatile Ferroelectric Switching of the Anomalous Spin Hall Effect in MnBi$_{2}$Te$_{4}$/In$_{2}$Se$_{3}$ Heterostructures}

\author{X. Zhang}
\affiliation{College of Intelligent Manufacturing, Xi'an University, Xi'an 710065, China}

\author{K. Rao}
\affiliation{State Key Laboratory for Mechanical Behavior of Materials, School of Materials Science and Engineering, Xi'an Jiaotong University, Xi'an, Shaanxi 710049, China}

\author{Zhi-Xin Guo}
\email{zxguo08@xjtu.edu.cn}
\affiliation{State Key Laboratory for Mechanical Behavior of Materials, School of Materials Science and Engineering, Xi'an Jiaotong University, Xi'an, Shaanxi 710049, China}

\date{\today}

\begin{abstract}
The anomalous spin Hall effect (ASHE) generates spin currents polarized parallel to their flow and enables unconventional spin-orbit torques, but its intrinsic magnitude is limited by crystal symmetry and fixed once the material is chosen. Here, using first-principles calculations, we show that a ferroelectric In$_{2}$Se$_{3}$ substrate switches the ASHE of monolayer MnBi$_{2}$Te$_{4}$ on and off in a nonvolatile way. The polar interface breaks the inversion symmetry of MnBi$_{2}$Te$_{4}$ and enhances its anomalous and conventional spin Hall conductivities by factors of 1.3--1.8 and 2.1. More importantly, polarization reversal converts the band alignment from type I to type III, in which the MnBi$_{2}$Te$_{4}$ valence band and the In$_{2}$Se$_{3}$ conduction band hybridize near $\Gamma$. These interfacial hybridized states carry a large spin Berry curvature, so that at moderate hole doping the anomalous spin Hall conductivity of the two polarization states differs by a factor of 11--14. On this basis, we propose a ferroelectric-gated device in which a gate pulse switches the anomalous spin current and the remanent polarization retains the state without power. These results identify interfacial hybridization controlled by ferroelectric band alignment as a design principle for nonvolatile, reconfigurable spin sources.
\end{abstract}

\maketitle

Spin-orbit torques (SOTs) generated by the spin Hall effect (SHE) provide an efficient way to switch magnetization electrically \cite{Sinova2015,Miron2011,Liu2012}. In the conventional SHE, the charge current, the spin current, and the spin polarization are mutually orthogonal, which restricts the symmetry of the resulting torques. Spin currents whose polarization is parallel to a flow direction lift this restriction and are a prerequisite for unconventional spin-orbit torques. Such currents have been observed in low-symmetry spin sources such as WTe$_{2}$ \cite{MacNeill2017} and CuPt \cite{Liu2021NN} and in magnetic materials \cite{Humphries2017,Kimata2019,Chen2021}, where the effect is referred to as the anomalous spin Hall effect (ASHE) \cite{Wang2021,Li2023}. However, symmetry generally limits the ASHE. We have shown that the intrinsic ASHE originates from an order-parameter-induced spin-dependent electric field, which generates anomalous spin currents through the spin-orbit interaction (SOI), and that in centrosymmetric systems the inversion-breaking part of this field vanishes, so that only the magnetization contributes \cite{Li2023}. As a result, the largest anomalous spin Hall conductivity (ASHC) computed for Mn$_{2}$Au is only 19\% of its conventional spin Hall conductivity (CSHC) \cite{Li2023}. Moreover, the ASHE of a given material is fixed by its crystal and magnetic structures, whereas memory and logic applications call for a spin source that can be reconfigured electrically and retains its state without power.

A ferroelectric offers both ingredients. Because any order parameter that breaks inversion symmetry contributes to the ASHE \cite{Li2023}, interfacing a magnet with a ferroelectric naturally offers a route to a larger ASHE, and because the remanent polarization can be reversed by a voltage pulse, the same interface may switch the ASHE in a nonvolatile way. Ferroelectric control of spin-charge conversion has been demonstrated experimentally in GeTe \cite{Varotto2021} and in oxide two-dimensional electron gases \cite{Grezes2023}. First-principles calculations have predicted ferroelectric modulation of spin transport in graphene/In$_{2}$Se$_{3}$ \cite{Milivojevic2026} and GeSb/In$_{2}$Se$_{3}$ \cite{Tripathy2025}, of the SOT in Fe$_{3}$GeTe$_{2}$/In$_{2}$Se$_{3}$ \cite{Pan}, and of the spin Hall conductivities of sliding-ferroelectric bilayer WTe$_{2}$ \cite{Wu2026}. We have also shown that polarization-dependent charge transfer from a ferroelectric substrate tunes the spin Hall angle of Bi$_{2}$Se$_{3}$ \cite{Lu2022}, and that a ferroelectric substrate can switch the magnetic and transport properties of van der Waals magnets in nonvolatile devices \cite{Li2022npj,Liu2025APL}. In MnBi$_{2}$Te$_{4}$/In$_{2}$Se$_{3}$, the polarization also controls the anomalous and quantum anomalous Hall effects \cite{Xu2024,Li2025}. The previous studies have widely addressed nonmagnetic systems, the total spin-orbit torque, and even the charge Hall response of magnets. However, whether ferroelectric polarization can switch the ASHE of a magnet on and off in a nonvolatile way, by which mechanism, and how strongly the ferroelectric substrate enhances it remain unexplored.

In this Letter, we show that the two-dimensional (2D) ferroelectric $\alpha$-In$_{2}$Se$_{3}$ \cite{Ding2017,Zhou2017} switches the ASHE of the intrinsic magnetic topological insulator MnBi$_{2}$Te$_{4}$ (MBT) \cite{Li2019,Otrokov2019,Deng2020,Zhang2019,Rao2026} on and off in a nonvolatile way, and that the switch originates from interfacial hybridization controlled by the ferroelectric band alignment. The polar interface acts through two channels: its broken inversion enhances the ASHE, and interfacial hybridization switches it. In the most stable, hollow stacking, the heterostructure keeps the threefold rotation and the vertical mirrors of MBT and loses only inversion. We focus on a charge current normal to a mirror, for which the ASHE is symmetry allowed in all structures. Freestanding monolayer MBT exhibits a weak, symmetry-limited ASHE. First, the polar interface enhances both the ASHC and the CSHC of MBT, by factors of 1.3--1.8 and 2.1, in both polarization states. More importantly, polarization reversal switches the band alignment from type I to type III, in which the MBT valence band and the In$_{2}$Se$_{3}$ conduction band cross near $\Gamma$; the resulting interfacial hybridized states switch on a large ASHC, so that at moderate hole doping the ASHC of the two polarization states differs by a factor of 11--14, while the CSHC of MBT switches along with it through a 122-meV shift of the MBT valence band. Combining the two, we propose a nonvolatile ferroelectric-gated spin Hall device.

First-principles calculations were performed with VASP \cite{Kresse1996} using the projector augmented-wave method \cite{Bloechl1994,Kresse1999}, the Perdew-Burke-Ernzerhof functional \cite{Perdew1996}, and GGA+\emph{U} (\(U_{\mathrm{eff}} = 3\) eV) for Mn 3\emph{d} \cite{Dudarev1998}, with spin-orbit coupling and the magnetization along \emph{z}. The heterostructure was modeled with a 1 $\times$ 1 supercell at the lattice constant of MBT (\emph{a} = 4.341 \AA{}) and a dipole correction along \emph{z}. Atomic positions were relaxed with the D3(BJ) van der Waals correction \cite{Grimme2010,Grimme2011} until the forces were below 0.01 eV/\AA{}, and the energies of the different stackings were obtained from single-point calculations including spin-orbit coupling and \emph{U} on the relaxed structures. Wannier functions were constructed from Mn \emph{d}, Bi \emph{p}, Te \emph{p}, In \emph{s}, and Se \emph{p} projections, with a frozen window extending to 2 eV above \(E_F\) (about 4 eV for freestanding MBT, with Mn \emph{d}, Bi \emph{p}, and Te \emph{p} projections). Because the spin Hall tensor of a low-symmetry interface is sensitive to the construction of the Wannier functions, we constructed symmetry-adapted Wannier functions \cite{Sakuma2013} with WannierBerri \cite{Tsirkin2021} and IrRep \cite{Iraola2022}, which keep the mirror-forbidden components below 5\% of the allowed ones in both polarization states. Because the spin Hall conductivity is evaluated between the points of the Wannier mesh, we further checked the interpolated spin texture against the DFT one and repeated the construction on a denser mesh. Following Ref.~\cite{Li2023}, both the CSHC and the ASHC were obtained from the Kubo formula \cite{Qiao2018},
\begin{equation}
\sigma^{\gamma}_{\alpha\beta} = -\frac{e^{2}}{\hbar}\frac{1}{VN_{k}}\sum_{\mathbf{k}}\sum_{n} f_{n\mathbf{k}}\,\Omega^{\gamma}_{n,\alpha\beta}(\mathbf{k}),
\label{eq:kubo}
\end{equation}
where \(\alpha\), \(\beta\), and \(\gamma\) denote the directions of the spin current, the electric field (charge current), and the spin polarization, \emph{V} is the cell volume, \(N_{k}\) is the number of \(\mathbf{k}\) points, and \(f_{n\mathbf{k}}\) is the Fermi-Dirac distribution. The band-resolved spin Berry curvature is
\begin{equation}
\Omega^{\gamma}_{n,\alpha\beta}(\mathbf{k}) = \hbar^{2}\sum_{m\neq n}\frac{-2\,\mathrm{Im}\left[\langle n\mathbf{k}|\tfrac{1}{2}\{\hat{\sigma}_{\gamma},\hat{v}_{\alpha}\}|m\mathbf{k}\rangle\langle m\mathbf{k}|\hat{v}_{\beta}|n\mathbf{k}\rangle\right]}{(\epsilon_{n\mathbf{k}} - \epsilon_{m\mathbf{k}})^{2}},
\label{eq:sbc}
\end{equation}
with \(\hat{\sigma}_{\gamma}\) the Pauli matrix and \(\hat{v}\) the velocity operator. The CSHC corresponds to mutually orthogonal \(\alpha\), \(\beta\), and \(\gamma\), whereas the ASHC has \(\gamma\) parallel to \(\alpha\) or \(\beta\); the latter is nonzero only when an order parameter enters the band structure through the spin-orbit interaction \cite{Li2023}. Equations~(\ref{eq:kubo}) and (\ref{eq:sbc}) were evaluated by Wannier interpolation with postw90 \cite{Pizzi2020}, summing over all bands of the heterostructure. To identify the layer that carries the response, we also replaced \(\hat{\sigma}_{\gamma}\) in Eq.~(\ref{eq:sbc}) by its projection onto the Wannier functions centered in MBT or in In$_{2}$Se$_{3}$. We report sheet conductances \(\sigma^{\mathrm{2D}} = \sigma^{\mathrm{3D}}c\), with \emph{c} the supercell height, in units of 10$^{-5}$ ($\hbar$/e) S. The calculation parameters, Wannier band fits, symmetry, spin-texture, and convergence tests are summarized in Sec.~S1 of the Supplemental Material \cite{SM}.

\begin{figure*}[t]
\begin{center}
\includegraphics[angle= 0,width=0.98\textwidth]{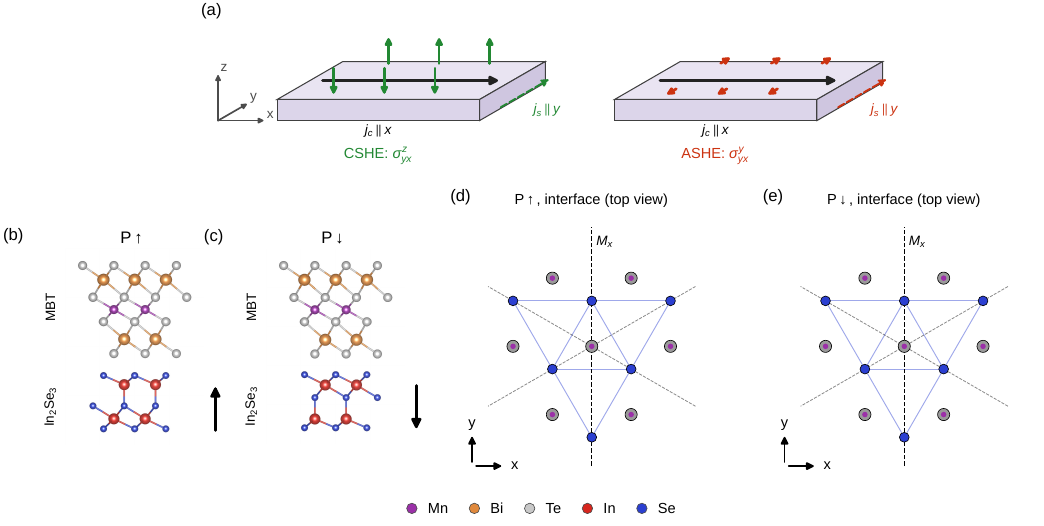}
\caption{
Spin Hall geometry and atomic structures. (a) Conventional (CSHE) and anomalous (ASHE) spin Hall effects for a charge current \(j_c\) along \emph{x}. Both generate a spin current \(j_s\) along \emph{y}; its polarization is along \emph{z} for the CSHE (\(\sigma^{z}_{yx}\)) and along \emph{y}, parallel to the spin flow, for the ASHE (\(\sigma^{y}_{yx}\)). Arrows at the two edges denote the accumulated spins. (b),(c) Side views (along \emph{y}) of the relaxed MnBi$_{2}$Te$_{4}$/In$_{2}$Se$_{3}$ heterostructure in the hollow stacking for P$\uparrow$ and P$\downarrow$; dashed lines mark the unit cell and black arrows the In$_{2}$Se$_{3}$ polarization. Purple, orange, gray, red, and blue spheres denote Mn, Bi, Te, In, and Se atoms, respectively. (d),(e) Interfacial registry of the hollow stacking (top view): the lowest Te atoms of MnBi$_{2}$Te$_{4}$ (gray, with the Mn atoms above them in purple) sit above the centers of the triangles of the topmost Se layer of In$_{2}$Se$_{3}$ (blue). Dashed lines mark the three mirror planes; \emph{x} is normal to \(M_x\) and \emph{y} lies in it. Both structures have magnetic space group \(P3m'1\).}
\label{fig1}
\end{center}
\end{figure*}

We first discuss the atomic structure and symmetry properties (Fig.~\ref{fig1}). Monolayer MBT has space group \(P\bar{3}m1\) and, with the magnetization along \emph{z}, magnetic point group \(\bar{3}m'\). On the In$_{2}$Se$_{3}$ substrate, we consider the top, hollow, and bridge stackings defined in Ref.~\cite{Ning2025} and find that the hollow stacking is the most stable for both polarizations. The bridge stacking, relaxed with fixed in-plane coordinates because it otherwise slides to the hollow registry, lies 62 meV (P$\uparrow$) and 77 meV (P$\downarrow$) per unit cell higher, and the top stacking 180 meV (P$\uparrow$) and 224 meV (P$\downarrow$) higher (Sec.~S2 of the Supplemental Material \cite{SM}). In the hollow stacking, the lowest Te atoms of MBT, together with the Mn atoms directly above them, sit above the center of a triangle of the topmost Se layer of In$_{2}$Se$_{3}$ [Figs.~\ref{fig1}(d) and \ref{fig1}(e)]. This registry preserves the threefold rotation and the three vertical mirrors of MBT, whereas the polar In$_{2}$Se$_{3}$ layer removes inversion. With the magnetization along \emph{z}, both polarization states therefore have magnetic space group \(P3m'1\), in which the mirrors appear combined with time reversal. We take \emph{x} normal to one of the mirrors, \(M_x\), and \emph{y} in it, as shown in Figs.~\ref{fig1}(d) and \ref{fig1}(e). The same frame applies to both polarization states and to freestanding MBT, so no rotation of the tensors is needed.

The mirror fixes which intrinsic spin Hall components exist for a given current direction. For the full Kubo-Bastin tensor, \(M_x\) combined with time reversal only relates the spin conductivity to its Onsager-reciprocal counterpart and imposes no restriction by itself \cite{Seemann2015}. The intrinsic contribution computed here, however, is even under time reversal, so for it \(M_x\) combined with time reversal imposes the same constraints as \(M_x\). For a charge current along \emph{x}, these constraints allow the conventional component \(\sigma^{z}_{yx}\) and the anomalous component \(\sigma^{y}_{yx}\) and forbid \(\sigma^{x}_{yx}\) and \(\sigma^{y}_{xx}\). The latter two components are odd under time reversal and could arise only from Fermi-surface, disorder-dependent contributions, which are beyond the present intrinsic calculation. Here we refer to them as mirror-forbidden in this sense. Following Ref.~\cite{Li2023}, we refer to \(\sigma^{z}_{yx}\), whose spin current (\emph{y}), charge current (\emph{x}), and spin polarization (\emph{z}) are mutually orthogonal, as the CSHC, and to \(\sigma^{y}_{yx}\), whose polarization is parallel to the flow of the spin current, as the ASHC [Fig.~\ref{fig1}(a)]. Both describe a spin current along \emph{y} driven by the same charge current. The threefold rotation further requires \(\sigma^{x}_{xx} = -\sigma^{x}_{yy} = -\sigma^{y}_{xy} = -\sigma^{y}_{yx}\) for the in-plane components and \(\sigma^{z}_{xy} = -\sigma^{z}_{yx}\) for the conventional ones, so the substrate leaves the shape of the in-plane tensor identical to that of freestanding MBT and changes only its magnitude. By the same rotation, a charge current along any of the three mirror normals produces the same response. For a charge current along \emph{y}, in contrast, the mirror forbids the anomalous component with polarization parallel to the spin flow, \(\sigma^{x}_{xy}\), and the remaining \(\sigma^{y}_{xy}\) is polarized along the charge current. We therefore focus on charge currents along \emph{x} in the following; the full in-plane tensors for charge currents along \emph{x} and \emph{y} are given in Sec.~S3 of the Supplemental Material \cite{SM}.

\begin{figure}[htbp]
\begin{center}
\includegraphics[angle= 0,width=0.98\linewidth]{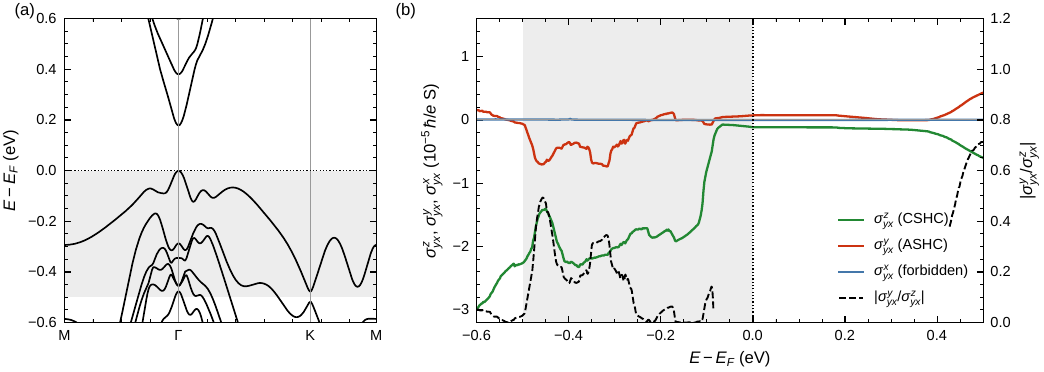}
\caption{
Symmetry-limited spin Hall response of freestanding monolayer MnBi$_{2}$Te$_{4}$. (a) Band structure with spin-orbit coupling and the magnetization along \emph{z}. (b) Spin Hall conductivities for a charge current along \emph{x}: the conventional component \(\sigma^{z}_{yx}\) (green), the anomalous component \(\sigma^{y}_{yx}\) (red), and the mirror-forbidden component \(\sigma^{x}_{yx}\) (blue), which vanishes for the intrinsic response. The dashed line (right axis) gives the ratio \(|\sigma^{y}_{yx}/\sigma^{z}_{yx}|\), shown where \(|\sigma^{z}_{yx}|\) exceeds 0.3 $\times$ 10$^{-5}$ ($\hbar$/(e) S. The shaded window \(-0.5 \le E - E_F \le 0\) eV is used for the averages in the text, and the dotted line marks the Fermi level.}
\label{fig2}
\end{center}
\end{figure}

Freestanding monolayer MBT exhibits a sizable CSHC but a weak ASHE (Fig.~\ref{fig2}). With \(U_{\mathrm{eff}} = 3\) eV, MBT is a semiconductor with a direct gap of 0.18 eV at $\Gamma$ [Fig.~\ref{fig2}(a)]. Both conductivities are small inside the gap and rise sharply once the Fermi level moves into the valence bands of MBT [Fig.~\ref{fig2}(b)]. The CSHC reaches $-$2.32 $\times$ 10$^{-5}$ ($\hbar$/e) S at \(E - E_F = -0.38\) eV, whereas \(\sigma^{y}_{yx}\) reaches only $-$0.74 $\times$ 10$^{-5}$ ($\hbar$/e) S at $-$0.32 eV. Averaged over the hole-doped window \(-0.5 \le E - E_F \le 0\) eV, the magnitudes are 0.25 and 1.55 $\times$ 10$^{-5}$ ($\hbar$/e) S, so the ASHC is only 15\% of the CSHC; we use such window averages in the following because they do not depend on the position of a single peak. As required by the symmetry, the mirror-forbidden component \(\sigma^{x}_{yx}\) stays below 10$^{-7}$ ($\hbar$/e) S, and \(\sigma^{x}_{xx} = -\sigma^{y}_{yx}\) holds as required by the threefold rotation. In the language of Ref.~\cite{Li2023}, the ASHC of freestanding MBT arises from the magnetization alone, because inversion symmetry forces the out-of-plane effective spin-dependent electric field to vanish; this explains why the ASHC remains small.

\begin{figure}[htbp]
\begin{center}
\includegraphics[angle= 0,width=0.98\linewidth]{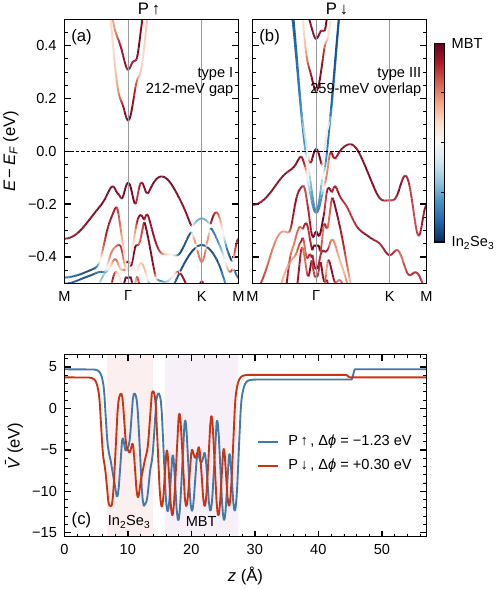}
\caption{
Polarization-controlled band alignment of the heterostructure. (a),(b) Layer-resolved band structures for P$\uparrow$ and P$\downarrow$; the color scale gives the relative weight on MnBi$_{2}$Te$_{4}$ (MBT, red) and In$_{2}$Se$_{3}$ (blue). The alignment changes from type I, with both band edges in MBT and a 212-meV gap (P$\uparrow$), to type III, with a 259-meV overlap between the MBT valence band and the In$_{2}$Se$_{3}$ conduction band (P$\downarrow$). Energies are measured from the Fermi level of the self-consistent calculation. (c) Plane-averaged electrostatic potential along \emph{z} for P$\uparrow$ (blue) and P$\downarrow$ (red); shaded regions mark the In$_{2}$Se$_{3}$ and MBT layers. \(\Delta\phi\) is the potential difference between the vacuum regions on the MBT side and on the In$_{2}$Se$_{3}$ side.}
\label{fig3}
\end{center}
\end{figure}

We next show that reversing the polarization switches the heterostructure from a type-I semiconductor to a type-III semimetal (Fig.~\ref{fig3}). For P$\uparrow$, both band edges derive from MBT: its valence-band maximum, on the $\Gamma$-K line, lies at $-$0.096 eV and its conduction-band minimum, at $\Gamma$, at +0.12 eV, leaving an indirect gap of 212 meV that is nested within the gap of In$_{2}$Se$_{3}$, whose conduction band starts about 0.6 eV above \(E_F\) [Fig.~\ref{fig3}(a)]. In contrast, for P$\downarrow$, the In$_{2}$Se$_{3}$ conduction band falls to $-$0.23 eV at $\Gamma$, below the MBT valence-band maximum at +0.03 eV, producing an overlap of 259 meV [Fig.~\ref{fig3}(b)]. The switch is driven by the out-of-plane dipole of In$_{2}$Se$_{3}$, which sets the electrostatic potential step \(\Delta\phi\) across the heterostructure \cite{Liu2025APL} and thereby the energy of the In$_{2}$Se$_{3}$ bands relative to those of MBT. Polarization reversal changes \(\Delta\phi\) from $-$1.23 eV (P$\uparrow$) to +0.30 eV (P$\downarrow$) [Fig.~\ref{fig3}(c)], which lowers the In$_{2}$Se$_{3}$ conduction band below the MBT valence-band maximum and thus determines how many holes MBT receives, i.e., where its spin Hall response sets in. In the type-III alignment of P$\downarrow$, electrons flow from the MBT valence band into the In$_{2}$Se$_{3}$ conduction band. Integrating the charge-density difference up to the interface gives a transfer of 0.031 $e$ per unit cell from MBT to In$_{2}$Se$_{3}$, more than twice the 0.014 $e$ of P$\uparrow$ (Sec.~S4 of the Supplemental Material \cite{SM}). The transferred electrons leave holes at the top of the MBT valence band, which moves the MBT valence-band edge above \(E_F\) for P$\downarrow$ but leaves it below \(E_F\) for P$\uparrow$. For comparison, in freestanding MBT this edge lies close to \(E_F\) [Fig.~\ref{fig2}(a)]. Because the spin Hall response of MBT sets in sharply at its valence-band edge, the position of this edge relative to \(E_F\) dominates the spin Hall response of the heterostructure. The substrate is thus expected to modulate both the ASHC and the CSHC, and the ferroelectric polarization to set the extent of this modulation in a nonvolatile way. Besides shifting the bands, polarization reversal also strengthens the coupling between the two layers. Following Refs.~\cite{Zhang2024PRB,Ning2025}, we define the binding energy as \(E_b = (E_{\mathrm{tot}} - E_{\mathrm{MBT}} - E_{\mathrm{In_2Se_3}})/S\), with \(E_{\mathrm{tot}}\), \(E_{\mathrm{MBT}}\), and \(E_{\mathrm{In_2Se_3}}\) the energies of the heterostructure and of the two isolated layers at the same geometry and \emph{S} the interface area. From P$\uparrow$ to P$\downarrow$, the vertical distance between the interfacial Te and Se layers shrinks from 2.66 to 2.48 \AA{}, \(E_b\) increases in magnitude from $-$23.4 to $-$29.9 meV/\AA$^{2}$, and the charge redistributed within the van der Waals gap nearly doubles (Sec.~S4 of the Supplemental Material \cite{SM}). Both values of \(E_b\) are typical of van der Waals interfaces, but the stronger coupling of P$\downarrow$ becomes important for the hybridization discussed below.

\begin{figure*}[t]
\begin{center}
\includegraphics[angle= 0,width=0.98\textwidth]{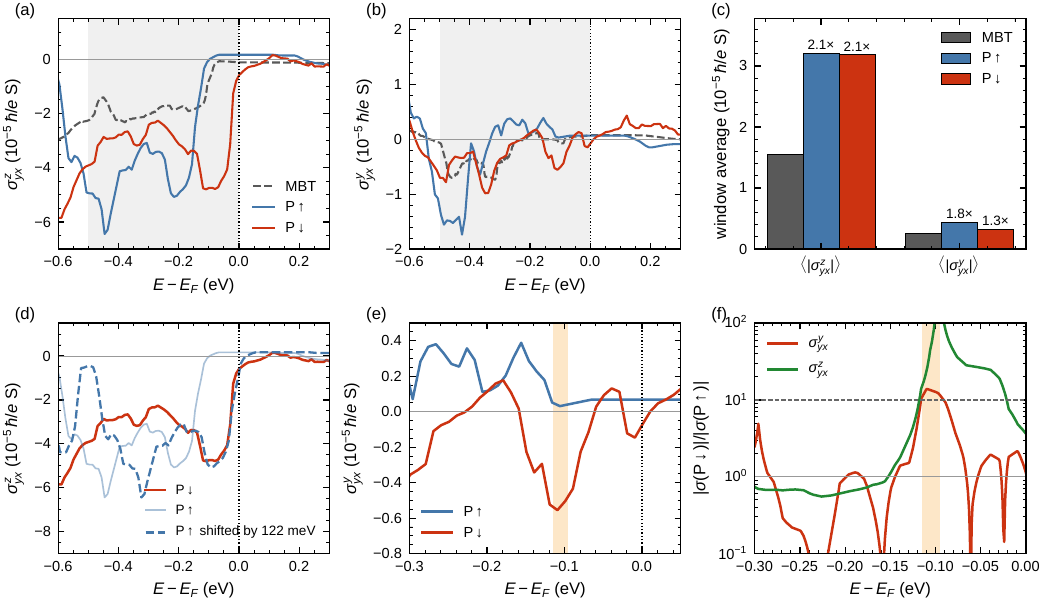}
\caption{
Two manifestations of the ferroelectric control of the spin Hall response for a charge current along \emph{x}: enhancement [(a)-(c)] and polarization asymmetry [(d)-(f)]. (a) Conventional component \(\sigma^{z}_{yx}\) and (b) anomalous component \(\sigma^{y}_{yx}\) of the heterostructure with P$\uparrow$ (blue) and P$\downarrow$ (red), compared with freestanding MnBi$_{2}$Te$_{4}$ (MBT, dashed gray), all in the frame with \emph{x} normal to \(M_x\). (c) Magnitudes averaged over the shaded window \(-0.5 \le E - E_F \le 0\) eV; numbers give the enhancement relative to freestanding MBT. (d) \(\sigma^{z}_{yx}\) of P$\downarrow$ (red) compared with that of P$\uparrow$ before (light blue) and after (dashed blue) a rigid shift of 122 meV. (e) \(\sigma^{y}_{yx}\) near \(E_F\) for the two polarization states. (f) Ratio of the magnitudes for P$\downarrow$ and P$\uparrow$ at the same Fermi level for \(\sigma^{y}_{yx}\) (red) and \(\sigma^{z}_{yx}\) (green); the P$\uparrow$ magnitude is floored at 0.04 $\times$ 10$^{-5}$ ($\hbar$/(e) S to avoid dividing by its zero crossings. The shaded band in (e) and (f) marks the window in which the ratio of \(\sigma^{y}_{yx}\) exceeds 10.}
\label{fig4}
\end{center}
\end{figure*}

The expected modulation is confirmed by the spin Hall conductivities of the heterostructure (Fig.~\ref{fig4}), which reveal the first effect of the ferroelectric substrate: in both polarization states, the substrate enhances both the ASHC and the CSHC below the Fermi level [Figs.~\ref{fig4}(a)-\ref{fig4}(c)]. The anomalous component \(\sigma^{y}_{yx}\) peaks at $-$1.74 $\times$ 10$^{-5}$ ($\hbar$/e) S at $-$0.43 eV for P$\uparrow$ and at $-$0.98 $\times$ 10$^{-5}$ ($\hbar$/e) S at $-$0.35 eV for P$\downarrow$, 2.4 and 1.3 times the peak of freestanding MBT [Fig.~\ref{fig4}(b)]. Averaged over the window, \(|\sigma^{y}_{yx}|\) increases from 0.25 $\times$ 10$^{-5}$ ($\hbar$/e) S to 0.44 $\times$ 10$^{-5}$ (P$\uparrow$) and 0.33 $\times$ 10$^{-5}$ ($\hbar$/e) S (P$\downarrow$), i.e., by factors of 1.8 and 1.3, and \(|\sigma^{z}_{yx}|\) increases from 1.55 $\times$ 10$^{-5}$ ($\hbar$/e) S to 3.21 $\times$ 10$^{-5}$ and 3.18 $\times$ 10$^{-5}$ ($\hbar$/e) S, i.e., by a factor of 2.1 in both states [Fig.~\ref{fig4}(c)]. Since both the anomalous and the conventional spin currents exert torques, the substrate strengthens both channels available for SOT switching. Note that the mirror-forbidden components \(\sigma^{x}_{yx}\) and \(\sigma^{y}_{xx}\) remain below 0.02 $\times$ 10$^{-5}$ ($\hbar$/e) S on average in both states, less than 5\% of \(|\sigma^{y}_{yx}|\), so the enhancement is carried by the mirror-allowed components.

Because the hollow stacking keeps the threefold rotation, inversion is the only symmetry that the substrate removes. The CSHC requires no broken symmetry; we attribute its enhancement to the orbital hybridization between the interfacial Te \emph{p} states of MBT and the Se \emph{p} states of In$_{2}$Se$_{3}$, which reshapes the MBT valence states near $\Gamma$ and strengthens their spin Berry curvature. The ASHC benefits, in addition, from the broken inversion. In the framework of Ref.~\cite{Li2023}, the ferroelectric dipole produces an out-of-plane effective spin-dependent electric field \(E^{p}_{\mathrm{eff},z}\). This field enters the SOI as
\begin{equation}
H_{\mathrm{SOI}} = \frac{\hbar e}{2mc^{2}}\,E^{p}_{\mathrm{eff},z}\left(\sigma_{y}v_{x} - \sigma_{x}v_{y}\right)
\label{eq:soi}
\end{equation}
and therefore generates spin currents polarized in the plane, i.e., it acts on the ASHC but not on the CSHC. This term is invariant under \(M_x\), so it can enhance \(\sigma^{y}_{yx}\) but cannot generate the forbidden \(\sigma^{x}_{yx}\) and \(\sigma^{y}_{xx}\), consistent with Fig.~\ref{fig4}. By symmetry, \(E^{p}_{\mathrm{eff},z}\) vanishes in freestanding MBT and becomes allowed on the polar substrate. To estimate it, we averaged the local field \(E^{p}_{z}(\mathbf{r})\), obtained from the spin-resolved charge densities, over the MBT layer with the charge density as the weight (Sec.~S5 of the Supplemental Material \cite{SM}). The average is $-$9.1 $\times$ 10$^{-4}$ V/\AA{} for P$\uparrow$ and $-$9.7 $\times$ 10$^{-4}$ V/\AA{} for P$\downarrow$, more than twenty times the numerical baseline of $-$0.4 $\times$ 10$^{-4}$ V/\AA{} for freestanding MBT. The field is nearly the same in the two states and thus underlies their common enhancement of the ASHC. The difference between the two enhancement factors (1.8 and 1.3) comes instead from the polarization-dependent band alignment discussed below. Consistent with the preserved threefold rotation, the window averages of \(|\sigma^{x}_{xx}|\) and \(|\sigma^{y}_{yx}|\) agree within 3\% in both states, so the substrate scales the in-plane anomalous response without redistributing it among the components.

\begin{figure*}[t]
\begin{center}
\includegraphics[angle= 0,width=0.98\textwidth]{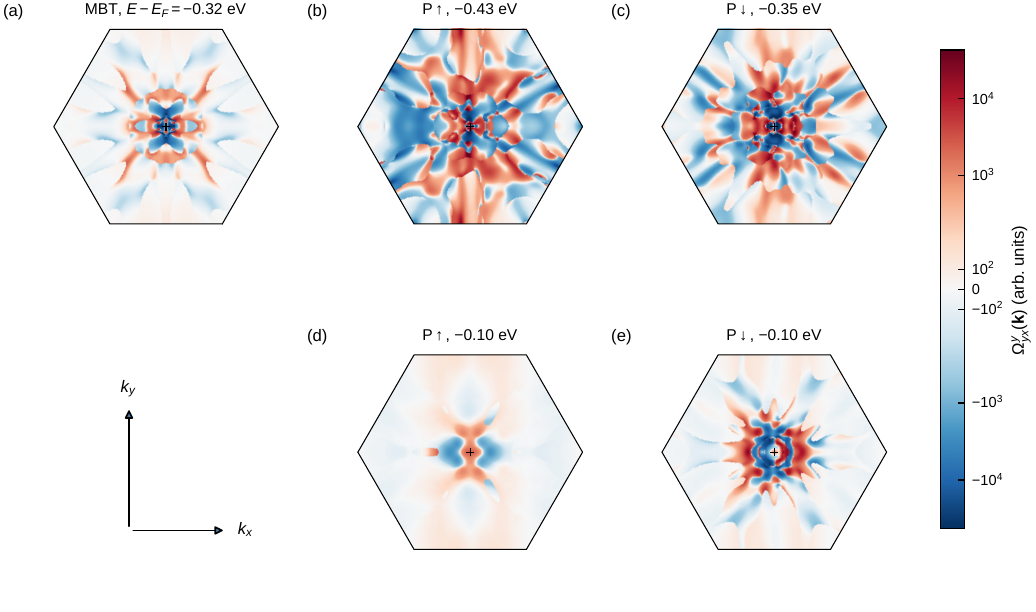}
\caption{
Momentum-resolved origin of the anomalous spin Hall conductivity. Spin Berry curvature \(\Omega^{y}_{yx}(\mathbf{k}) = \sum_{n} f_{n\mathbf{k}}\Omega^{y}_{n,yx}(\mathbf{k})\) [Eqs.~(\ref{eq:kubo}) and (\ref{eq:sbc})], with \emph{x} normal to \(M_x\). Top row: at the energy of the largest \(|\sigma^{y}_{yx}|\) in the window for (a) freestanding MnBi$_{2}$Te$_{4}$, (b) P$\uparrow$ ($-$0.43 eV), and (c) P$\downarrow$ ($-$0.35 eV). Bottom row: at \(E - E_F = -0.10\) eV, inside the window of the polarization asymmetry, for (d) P$\uparrow$ and (e) P$\downarrow$. Red and blue denote positive and negative contributions on a symmetric logarithmic scale common to all panels; the curvature is multiplied by the cell height so that the panels compare sheet conductances. The hexagon marks the first Brillouin zone and the cross marks $\Gamma$.}
\label{fig5}
\end{center}
\end{figure*}

The momentum-resolved spin Berry curvature further locates the origin of the enhancement (Fig.~\ref{fig5}). At the energy of its largest ASHC within the window \(-0.5 \le E - E_F \le 0\) eV, freestanding MBT shows curvature of both signs concentrated around $\Gamma$, where the topmost valence bands of MBT reside, in a pattern symmetric under \(k_x \rightarrow -k_x\), as required by the mirror \(M_x\) [Fig.~\ref{fig5}(a)]. (A single component such as \(\Omega^{y}_{yx}(\mathbf{k})\) need not be invariant under the threefold rotation; \(\sigma^{x}_{xx} = -\sigma^{y}_{yx}\) holds only after integration over the zone.) Positive and negative regions largely compensate each other, and the region within 0.3 $|\Gamma M|$ of $\Gamma$ supplies essentially the entire net ASHC. On the substrate, the pattern keeps this mirror symmetry, and the Brillouin-zone-averaged magnitude of the curvature grows by a factor of about 4 in both states [Figs.~\ref{fig5}(b) and \ref{fig5}(c)], but contributions of opposite sign cancel more strongly, particularly for P$\uparrow$, so the net ASHC grows by only 1.3--1.8. We attribute the stronger curvature to the substrate-induced spin-dependent field, which acts on the MBT valence states. Consistently, the MBT part alone accounts for 80\% (P$\uparrow$) and 94\% (P$\downarrow$) of the window-averaged ASHC, i.e., about 1.4 and 1.2 times the ASHC of freestanding MBT (Sec.~S6 of the Supplemental Material \cite{SM}). The same maps also reveal the origin of the polarization asymmetry discussed next. At \(E - E_F = -0.10\) eV, the curvature of P$\downarrow$ is concentrated on a ring around $\Gamma$ [Fig.~\ref{fig5}(e)], where the MBT valence band and the In$_{2}$Se$_{3}$ conduction band anticross (see below), whereas for P$\uparrow$, whose Fermi level lies at its valence-band edge, only weak and nearly compensating contributions remain [Fig.~\ref{fig5}(d)]. The Brillouin-zone-averaged magnitudes of the two differ by a factor of about 5.

The second effect of the ferroelectric substrate is that the two polarization states act asymmetrically on the spin Hall response. To a first approximation, polarization reversal shifts this response rigidly in energy [Fig.~\ref{fig4}(d)]: shifting the P$\uparrow$ curve of \(\sigma^{z}_{yx}\) by 122 meV aligns the onset of its response with that of P$\downarrow$. The shift has the same origin as the band-alignment switch of Fig.~\ref{fig3}: the larger charge transfer of P$\downarrow$ moves the MBT valence-band edge above \(E_F\). Because the response sets in sharply at this edge, the shift alone makes the CSHC strongly asymmetric when the Fermi level lies between the valence-band edges of the two states [Fig.~\ref{fig4}(f)]. The ASHC is even more asymmetric [Figs.~\ref{fig4}(e) and \ref{fig4}(f)]. For $-$0.115 $\le E - E_F \le$ $-$0.095 eV, i.e., at moderate hole doping, \(|\sigma^{y}_{yx}|\) of P$\downarrow$ reaches 0.47--0.55 $\times$ 10$^{-5}$ ($\hbar$/e) S, whereas that of P$\uparrow$, whose Fermi level then lies within 20 meV of its valence-band edge, where the response has barely set in, stays below 0.05 $\times$ 10$^{-5}$ ($\hbar$/e) S. The ASHC of the two states therefore differs by a factor of 11--14 in this window, and by more than a factor of 5 between $-$0.115 and $-$0.085 eV [Fig.~\ref{fig4}(f)]. As shown next, this contrast exceeds what the rigid shift can produce.

To identify the states that carry the on state of P$\downarrow$, we project the spin operator onto the two layers (Sec.~S6 of the Supplemental Material \cite{SM}). At $-$0.10 eV, the ASHC of P$\downarrow$, $-$0.48 $\times$ 10$^{-5}$ ($\hbar$/e) S, consists of $-$0.75 $\times$ 10$^{-5}$ ($\hbar$/e) S from In$_{2}$Se$_{3}$ and +0.27 $\times$ 10$^{-5}$ ($\hbar$/e) S from MBT, whereas 93\% of its CSHC at this energy comes from MBT. The terms between the two layers are negligible, below 0.01 $\times$ 10$^{-5}$ ($\hbar$/e) S. A rigid shift of the MBT bands cannot produce such a large In$_{2}$Se$_{3}$ contribution, so the anomalous on state must have a different origin, namely interfacial hybridization, the second channel of the polar interface. As shown in Fig.~\ref{fig3}(b) and Fig.~S7(a) of the Supplemental Material \cite{SM}, in the type-III alignment of P$\downarrow$, the In$_{2}$Se$_{3}$ conduction band rises from $-$0.23 eV at $\Gamma$ and anticrosses the MBT valence band at 0.10--0.16 $|\Gamma M|$ from $\Gamma$, where the two bands mix almost equally (In$_{2}$Se$_{3}$ weight 0.4--0.6) and are separated by gaps of a few tens of meV. This hybridization requires two ingredients, both of which polarization reversal provides for P$\downarrow$: the type-III alignment, which brings the two bands into resonance near $\Gamma$, and the stronger interfacial coupling discussed above, which mixes them. A Fermi level at $-$0.10 eV cuts through this anticrossing. Along M-$\Gamma$-K, 99\% of the curvature summed over the occupied bands lies within 0.2 $|\Gamma M|$ of $\Gamma$, with its peak where the lower hybridized band is occupied and its partner just above the Fermi level is empty. In the full Brillouin zone, this region forms a ring that covers only about 3\% of the zone (Sec.~S6 of the Supplemental Material \cite{SM}). The hybridized states combine the exchange splitting and strong spin-orbit coupling of MBT with the broken inversion of the polar substrate, the ingredients of the intrinsic ASHE \cite{Li2023}, and the small anticrossing gaps make their spin Berry curvature large. Because these states are about half In$_{2}$Se$_{3}$ in character, the layer projection assigns most of their curvature to In$_{2}$Se$_{3}$, although only a small pocket of the In$_{2}$Se$_{3}$ conduction band is occupied. For P$\uparrow$, in contrast, the In$_{2}$Se$_{3}$ conduction band lies about 0.6 eV above the Fermi level, no such states exist, and the ASHC is carried by MBT, which supplies 79\% of its peak and essentially all of it near $-$0.10 eV. The hybridized states also explain why the contrast is so large: the MBT part alone differs between the two states by a factor of only about 3 at $-$0.10 eV (+0.27 versus +0.09 $\times$ 10$^{-5}$ ($\hbar$/e) S), so the rigid shift of the MBT bands by itself would give a modest asymmetry, and the order-of-magnitude switch of the ASHC arises from the hybridized states that exist only for P$\downarrow$. The CSHC, which is carried by MBT and follows the rigid shift, switches along with the ASHC, with a ratio above 10 over the wider range $-$0.115 $\le E - E_F \le$ $-$0.025 eV [Fig.~\ref{fig4}(f)]. Thus, with a suitably placed Fermi level, the polarization acts as a switch of the ASHE rather than merely as a tuning knob, and, because the polarization of In$_{2}$Se$_{3}$ is remanent, as a nonvolatile one.

\begin{figure}[htbp]
\begin{center}
\includegraphics[angle= 0,width=0.98\linewidth]{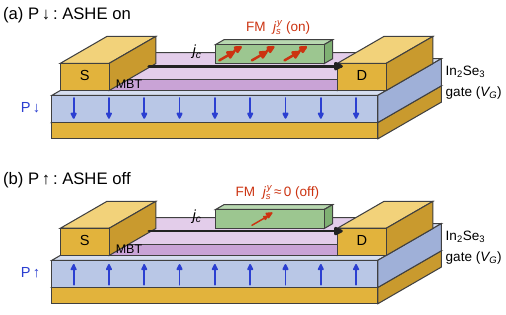}
\caption{
Proposed ferroelectric-gated ASHE device. A monolayer MnBi$_{2}$Te$_{4}$ (MBT) channel on ferroelectric In$_{2}$Se$_{3}$ carries a charge current \(j_c\) along \emph{x} between the source (S) and drain (D) electrodes. The anomalous spin current \(j^{y}_{s}\) flows along \emph{y}, is polarized along \emph{y}, and is absorbed by a ferromagnet (FM) at the channel edge. The gate below In$_{2}$Se$_{3}$ switches the polarization with a voltage pulse. (a) P$\downarrow$: the MBT valence band and the In$_{2}$Se$_{3}$ conduction band cross and hybridize at the Fermi level, and the ASHE is on. (b) P$\uparrow$: the bands do not cross, the Fermi level lies at the valence-band edge of MBT, and the ASHE is off.}
\label{fig6}
\end{center}
\end{figure}

Combining the enhanced on state with the polarization asymmetry, we propose a nonvolatile ferroelectric-gated ASHE device (Fig.~\ref{fig6}), in the spirit of our earlier designs for ferroelectric control of van der Waals magnets \cite{Li2022npj,Liu2025APL}. A monolayer MBT channel on In$_{2}$Se$_{3}$ is contacted by source and drain electrodes that drive a charge current along \emph{x} and set the Fermi level of the channel, and a gate electrode below In$_{2}$Se$_{3}$ switches its polarization. The anomalous spin current flows along \emph{y} with its polarization along \emph{y} and exerts an unconventional torque on a ferromagnet placed at the channel edge. The Fermi level is placed in the window of the ASHC asymmetry, around $-$0.10 eV, for example by chemical doping or by the work function of the electrodes, and the electrodes hold it there when the polarization is reversed. The P$\downarrow$ state then generates a sizable anomalous spin current [Fig.~\ref{fig6}(a)], whereas the P$\uparrow$ state generates more than ten times less [Fig.~\ref{fig6}(b)]. Only a voltage pulse on the gate is needed to switch between the two states, and the remanent polarization of In$_{2}$Se$_{3}$ keeps the selected state without power, so the device is nonvolatile. Because the CSHC switches together with the ASHC, the same structure also switches conventional SOTs.

In summary, we have shown that a ferroelectric In$_{2}$Se$_{3}$ substrate switches the intrinsic anomalous spin Hall effect of monolayer MnBi$_{2}$Te$_{4}$ on and off in a nonvolatile way. In the most stable hollow stacking and for a charge current along a mirror normal, the polar interface breaks inversion and enhances the ASHC by a factor of 1.3--1.8 and the CSHC by a factor of 2.1. More importantly, polarization reversal switches the band alignment from type I to type III, and interfacial hybridized states at the crossing of the MBT valence band and the In$_{2}$Se$_{3}$ conduction band carry a large spin Berry curvature; at moderate hole doping, the ASHC of the two polarization states then differs by a factor of 11--14, the CSHC of MBT switches along with it through a 122-meV shift, and the remanent polarization retains the selected state. Based on these effects, we have proposed a nonvolatile ferroelectric-gated ASHE device. These results identify interfacial hybridization controlled by ferroelectric band alignment as a design principle for nonvolatile, reconfigurable spin sources, and extend the order-parameter mechanism of Ref.~\cite{Li2023} to multiferroic van der Waals heterostructures.

\begin{acknowledgments}
This work was supported by the Ministry of Science and Technology of the People's Republic of China (2024YFA1408501), Natural Science Foundation of China (Grant No. 12474237), and Science Fund for Distinguished Young Scholars of Shaanxi Province (Grant No. 2024JC-JCQN-09).
\end{acknowledgments}

\textit{Data availability.} The data that support the findings of this article are available from the corresponding author upon reasonable request.


\begin{thebibliography}{}

\bibitem{Sinova2015}
J. Sinova, S. O. Valenzuela, J. Wunderlich, C. H. Back, and T. Jungwirth, Spin Hall effects, \textcolor{blue}{Rev.~Mod. Phys. \textbf{87}, 1213 (2015)}.

\bibitem{Miron2011}
I. M. Miron \emph{et al.}, Perpendicular switching of a single ferromagnetic layer induced by in-plane current injection, \textcolor{blue}{Nature \textbf{476}, 189 (2011)}.

\bibitem{Liu2012}
L. Liu, C.-F. Pai, Y. Li, H. W. Tseng, D. C. Ralph, and R. A. Buhrman, Spin-torque switching with the giant spin Hall effect of tantalum, \textcolor{blue}{Science \textbf{336}, 555 (2012)}.

\bibitem{MacNeill2017}
D. MacNeill, G. M. Stiehl, M. H. D. Guimaraes, R. A. Buhrman, J. Park, and D. C. Ralph, Control of spin--orbit torques through crystal symmetry in WTe$_{2}$/ferromagnet bilayers, \textcolor{blue}{Nat. Phys. \textbf{13}, 300 (2017)}.

\bibitem{Liu2021NN}
L. Liu \emph{et al.}, Symmetry-dependent field-free switching of perpendicular magnetization, \textcolor{blue}{Nat. Nanotechnol. \textbf{16}, 277 (2021)}.

\bibitem{Humphries2017}
A. M. Humphries \emph{et al.}, Observation of spin-orbit effects with spin rotation symmetry, \textcolor{blue}{Nat. Commun. \textbf{8}, 911 (2017)}.

\bibitem{Kimata2019}
M. Kimata \emph{et al.}, Magnetic and magnetic inverse spin Hall effects in a non-collinear antiferromagnet, \textcolor{blue}{Nature \textbf{565}, 627 (2019)}.

\bibitem{Chen2021}
X. Chen \emph{et al.}, Observation of the antiferromagnetic spin Hall effect, \textcolor{blue}{Nat. Mater. \textbf{20}, 800 (2021)}.

\bibitem{Wang2021}
X. R. Wang, Anomalous spin Hall and inverse spin Hall effects in magnetic systems, \textcolor{blue}{Commun. Phys. \textbf{4}, 55 (2021)}.

\bibitem{Li2023}
P. Li, J.-Z. Zhang, Z.-X. Guo, T. Min, and X. R. Wang, Intrinsic anomalous spin Hall effect, \textcolor{blue}{Sci. China Phys. Mech. Astron. \textbf{66}, 227511 (2023)}.

\bibitem{Varotto2021}
S. Varotto \emph{et al.}, Room-temperature ferroelectric switching of spin-to-charge conversion in germanium telluride, \textcolor{blue}{Nat. Electron. \textbf{4}, 740 (2021)}.

\bibitem{Grezes2023}
C. Grezes, A. Kandazoglou, M. Cosset-Cheneau, L. Arche, P. No\"{e}l, P. Sgarro, S. Auffret, K. Garello, M. Bibes, L. Vila, and J.-P. Attan\'{e}, Non-volatile electric control of spin-orbit torques in an oxide two-dimensional electron gas, \textcolor{blue}{Nat. Commun. \textbf{14}, 2590 (2023)}.

\bibitem{Milivojevic2026}
M. Milivojevi\'{c}, M. Mnich, P. Jureczko, M. Kurpas, and M. Gmitra, Ferroelectric switching control of spin current in graphene proximitized by In$_{2}$Se$_{3}$, \textcolor{blue}{Mater. Futures \textbf{5}, 015201 (2026)}.

\bibitem{Tripathy2025}
N. Tripathy, M. Faizee, and A. De Sarkar, Nonvolatile Rashba effect via ferroelectric switching in the GeSb/$\alpha$-In$_{2}$Se$_{3}$ heterostructure: Implications for spintronics and spin-caloritronics, \textcolor{blue}{J. Phys. Chem. C \textbf{129}, 19054 (2025)}.

\bibitem{Pan}
W. Pan, G. M. S. Brizolla, and J. Fabian, Ferroelectric-controllable spin-orbit torque in two-dimensional multiferroic heterostructure, \textcolor{blue}{arXiv:2608.07731}.

\bibitem{Wu2026}
C. Wu, P. Dong, K. Wei, H. Sun, and P. Li, Sliding ferroelectricity tunable conventional and anomalous spin Hall effects in bilayer 1T$^\prime$-WTe$_{2}$, \textcolor{blue}{Appl. Phys. Lett. \textbf{129}, 011901 (2026)}.

\bibitem{Lu2022}
Q. Lu, P. Li, Z. Guo, G. Dong, \emph{et al.}, Giant tunable spin Hall angle in sputtered Bi$_{2}$Se$_{3}$ controlled by an electric field, \textcolor{blue}{Nat. Commun. \textbf{13}, 1650 (2022)}.

\bibitem{Li2022npj}
P. Li, X.-S. Zhou, and Z.-X. Guo, Intriguing magnetoelectric effect in two-dimensional ferromagnetic/perovskite oxide ferroelectric heterostructure, \textcolor{blue}{npj Comput. Mater. \textbf{8}, 20 (2022)}.

\bibitem{Liu2025APL}
B. Liu, X. Zhang, W. Hou, H. Feng, Z. Dai, and Z.-X. Guo, High-performance nonvolatile spin FETs from 2D metallic ferromagnetic and ferroelectric multiferroic heterostructure, \textcolor{blue}{Appl. Phys. Lett. \textbf{126}, 243503 (2025)}.

\bibitem{Xu2024}
H. Xu, X. Li, H. Sang, Y. Zhang, W. Mu, and S. Qi, Layer-polarized anomalous Hall effect in the MnBi$_{2}$Te$_{4}$/In$_{2}$Se$_{3}$ (In$_{2}$Te$_{3}$) heterostructures, \textcolor{blue}{Mater. Today Quantum \textbf{3}, 100012 (2024)}.

\bibitem{Li2025}
J. Li, Q. Wu, and H. Weng, Ferroelectric switching of quantum anomalous Hall effects in MnBi$_{2}$Te$_{4}$ films, \textcolor{blue}{npj Quantum Mater. \textbf{10}, 89 (2025)}.

\bibitem{Ding2017}
W. Ding, J. Zhu, Z. Wang, Y. Gao, D. Xiao, Y. Gu, Z. Zhang, and W. Zhu, Prediction of intrinsic two-dimensional ferroelectrics in In$_{2}$Se$_{3}$ and other III$_{2}$-VI$_{3}$ van der Waals materials, \textcolor{blue}{Nat. Commun. \textbf{8}, 14956 (2017)}.

\bibitem{Zhou2017}
Y. Zhou \emph{et al.}, Out-of-plane piezoelectricity and ferroelectricity in layered $\alpha$-In$_{2}$Se$_{3}$ nanoflakes, \textcolor{blue}{Nano Lett. \textbf{17}, 5508 (2017)}.

\bibitem{Li2019}
J. Li, Y. Li, S. Du, Z. Wang, B.-L. Gu, S.-C. Zhang, K. He, W. Duan, and Y. Xu, Intrinsic magnetic topological insulators in van der Waals layered MnBi$_{2}$Te$_{4}$-family materials, \textcolor{blue}{Sci. Adv. \textbf{5}, eaaw5685 (2019)}.

\bibitem{Otrokov2019}
M. M. Otrokov \emph{et al.}, Prediction and observation of an antiferromagnetic topological insulator, \textcolor{blue}{Nature \textbf{576}, 416 (2019)}.

\bibitem{Deng2020}
Y. Deng, Y. Yu, M. Z. Shi, Z. Guo, Z. Xu, J. Wang, X. H. Chen, and Y. Zhang, Quantum anomalous Hall effect in intrinsic magnetic topological insulator MnBi$_{2}$Te$_{4}$, \textcolor{blue}{Science \textbf{367}, 895 (2020)}.

\bibitem{Zhang2019}
D. Zhang, M. Shi, T. Zhu, D. Xing, H. Zhang, and J. Wang, Topological axion states in the magnetic insulator MnBi$_{2}$Te$_{4}$ with the quantized magnetoelectric effect, \textcolor{blue}{Phys. Rev.~Lett. \textbf{122}, 206401 (2019)}.

\bibitem{Rao2026}
K. Rao, X. Zhang, W. S. Hou, \emph{et al.}, Dimensional evolution of anisotropic magnetoresistance in MnBi$_{2}$Te$_{4}$, \textcolor{blue}{Phys. Rev.~B \textbf{113}, 125401 (2026)}.

\bibitem{Kresse1996}
G. Kresse and J. Furthm\"{u}ller, Efficient iterative schemes for \emph{ab initio} total-energy calculations using a plane-wave basis set, \textcolor{blue}{Phys. Rev.~B \textbf{54}, 11169 (1996)}.

\bibitem{Bloechl1994}
P. E. Bl\"{o}chl, Projector augmented-wave method, \textcolor{blue}{Phys. Rev.~B \textbf{50}, 17953 (1994)}.

\bibitem{Kresse1999}
G. Kresse and D. Joubert, From ultrasoft pseudopotentials to the projector augmented-wave method, \textcolor{blue}{Phys. Rev.~B \textbf{59}, 1758 (1999)}.

\bibitem{Perdew1996}
J. P. Perdew, K. Burke, and M. Ernzerhof, Generalized gradient approximation made simple, \textcolor{blue}{Phys. Rev.~Lett. \textbf{77}, 3865 (1996)}.

\bibitem{Dudarev1998}
S. L. Dudarev, G. A. Botton, S. Y. Savrasov, C. J. Humphreys, and A. P. Sutton, Electron-energy-loss spectra and the structural stability of nickel oxide: An LSDA+U study, \textcolor{blue}{Phys. Rev.~B \textbf{57}, 1505 (1998)}.

\bibitem{Grimme2010}
S. Grimme, J. Antony, S. Ehrlich, and H. Krieg, A consistent and accurate \emph{ab initio} parametrization of density functional dispersion correction (DFT-D) for the 94 elements H-Pu, \textcolor{blue}{J. Chem. Phys. \textbf{132}, 154104 (2010)}.

\bibitem{Grimme2011}
S. Grimme, S. Ehrlich, and L. Goerigk, Effect of the damping function in dispersion corrected density functional theory, \textcolor{blue}{J. Comput. Chem. \textbf{32}, 1456 (2011)}.

\bibitem{Sakuma2013}
R. Sakuma, Symmetry-adapted Wannier functions in the maximal localization procedure, \textcolor{blue}{Phys. Rev.~B \textbf{87}, 235109 (2013)}.

\bibitem{Tsirkin2021}
S. S. Tsirkin, High performance Wannier interpolation of Berry curvature and related quantities with WannierBerri code, \textcolor{blue}{npj Comput. Mater. \textbf{7}, 33 (2021)}.

\bibitem{Iraola2022}
M. Iraola, J. L. Ma\~{n}es, B. Bradlyn, M. K. Horton, T. Neupert, M. G. Vergniory, and S. S. Tsirkin, IrRep: Symmetry eigenvalues and irreducible representations of \emph{ab initio} band structures, \textcolor{blue}{Comput. Phys. Commun. \textbf{272}, 108226 (2022)}.

\bibitem{Qiao2018}
J. Qiao, J. Zhou, Z. Yuan, and W. Zhao, Calculation of intrinsic spin Hall conductivity by Wannier interpolation, \textcolor{blue}{Phys. Rev.~B \textbf{98}, 214402 (2018)}.

\bibitem{Pizzi2020}
G. Pizzi \emph{et al.}, Wannier90 as a community code: new features and applications, \textcolor{blue}{J. Phys.: Condens. Matter \textbf{32}, 165902 (2020)}.

\bibitem{SM}
See Supplemental Material at \textcolor{red}{[URL will be inserted by publisher]} for the computational methods and tests, the energies of the stacking configurations, the full in-plane spin Hall tensors for charge currents along \emph{x} and \emph{y}, the interfacial coupling and charge transfer, the estimate of the spin-dependent electric field, and the layer-resolved spin Hall conductivities.

\bibitem{Ning2025}
H. L. Ning, M. Q. Dong, X. Zhang, J. S. Huang, B. Liu, Z.-X. Guo, and Y. Dong, Efficient spin transfer in the van der Waals heterostructure WTe$_{2}$/Fe$_{3}$GeTe$_{2}$ enabled by direct interlayer \emph{p}-orbital hybridization, \textcolor{blue}{Phys. Rev.~B \textbf{112}, 165426 (2025)}.

\bibitem{Seemann2015}
M. Seemann, D. K\"{o}dderitzsch, S. Wimmer, and H. Ebert, Symmetry-imposed shape of linear response tensors, \textcolor{blue}{Phys. Rev.~B \textbf{92}, 155138 (2015)}.

\bibitem{Zhang2024PRB}
X. Zhang, B. Liu, J. Huang, X. Cao, Y. Zhang, and Z.-X. Guo, Nonvolatile spin field-effect transistor based on VSi$_{2}$N$_{4}$/Sc$_{2}$CO$_{2}$ multiferroic heterostructure, \textcolor{blue}{Phys. Rev.~B \textbf{109}, 205105 (2024)}.

\end{thebibliography}
\end{document}